\documentclass[10pt,conference]{IEEEtran}
\IEEEoverridecommandlockouts
\usepackage{cite}
\usepackage{amsmath,amssymb,amsfonts}
\usepackage{algorithmic}
\usepackage{graphicx}
\graphicspath{{figures/}{../figures/}{../}}
\usepackage{textcomp}
\usepackage{xcolor}
\def\BibTeX{{\rm B\kern-.05em{\sc i\kern-.025em b}\kern-.08em
    T\kern-.1667em\lower.7ex\hbox{E}\kern-.125emX}}

\usepackage{pbalance}

\makeatletter
\newcommand{\linebreakand}{%
  \end{@IEEEauthorhalign}
  \hfill\mbox{}\par
  \mbox{}\hfill\begin{@IEEEauthorhalign}
}
\makeatother

\begin{document}
\title{Touching the Virtual, Seeing the Physical: Hybrid Simulation for Cultural Heritage in Multi-User VR \\

\thanks{We acknowledge funding by DFG, project ID 251654672 – TRR 161}
}

\author{%
\IEEEauthorblockN{Wilhelm Kerle-Malcharek*}
\IEEEauthorblockA{\textit{Computer and Information Science} \\
\textit{University of Konstanz}\\
Konstanz, Germany \\
wilhelm.kerle@uni-konstanz.de}
\and
\IEEEauthorblockN{Niklas Gröne*}
\IEEEauthorblockA{\textit{Computer and Information Science} \\
\textit{University of Konstanz}\\
Konstanz, Germany \\
niklas.groene@uni-konstanz.de}
\and
\IEEEauthorblockN{Karsten Klein}
\IEEEauthorblockA{\textit{Computer and Information Science} \\
\textit{University of Konstanz}\\
Konstanz, Germany \\
karsten.klein@uni-konstanz.de}
\linebreakand 
\IEEEauthorblockN{Steffen Diefenbach}
\IEEEauthorblockA{\textit{History} \\
\textit{University of Konstanz}\\
Konstanz, Germany \\
steffen.diefenbach@uni-konstanz.de}
\and
\IEEEauthorblockN{Ulf Hailer}
\IEEEauthorblockA{\textit{History} \\
\textit{University of Konstanz}\\
Konstanz, Germany \\
ulf.hailer@uni-konstanz.de}
\and
\IEEEauthorblockN{Falk Schreiber}
\IEEEauthorblockA{\textit{Computer and Information Science, University of Konstanz}, \\
Konstanz, Germany and 
\textit{Faculty of IT, Monash University}, \\
Clayton, Australia \\
falk.schreiber@uni-konstanz.de}
}

\maketitle

\begin{abstract}
Immersive technologies are continuously evolving, and virtual archaeology is a research area profiting from these developments. This paper present a novel approach to simulating light conditions within archaeological monument reconstructions using a collaborative virtual reality system. By integrating physical 3D-printed objects as tangible light sources, the system bridges the gap between the physical and digital worlds. The system uses HTC‑Vive trackers, a server‑client model, and standalone headsets to provide a low‑cost, wireless environment. We demonstrate our approach using the Maxentius mausoleum and oil lamps as examples, and discuss how this tangible interaction model enhances archaeological hypothesis testing.
\end{abstract}

\begin{IEEEkeywords}
virtual archaeology; cultural heritage; body tracking; immersive analytics; virtual reality; Maxentius mausoleum; physicalisation;
\end{IEEEkeywords}

\section{Introduction}
Affordable immersive technologies, such as virtual reality (VR), augmented reality (AR), holographic displays, and further technologies, have seen an increase in prevalence in several fields, including medicine and archaeology, with hundreds of related projects and publications~\cite{Ramtohul2024,RodriguezGarcia2024}.
The development and use of immersive technologies and methodologies to create virtual replicas in archaeology is also known as virtual archaeology~\cite{reilly1991towards}, and over the past few decades, it has developed its own research domain.
In this domain, we can differentiate between four main topics: collection management, curation, presentation, and research~\cite{doerr2009ontologies}, although this differentiation varies between single publications.
In research, the work of an archaeologist includes reconstructing artefacts or monuments, performing simulations like light or crowd simulations, analysing data in the form of artefact classification or spatio-temporal pattern analysis, and much more. 
Light simulations can, for example, help to verify or refute reconstruction hypotheses about monuments. By illuminating a model in 3D, the visibility of different parts of a given reconstruction becomes observable.
This can help to interpret the likelihood of architectural design choices and even help to interrogate or construct new hypotheses about the usage of the monument.  

The increasing adoption of immersive tools in this domain raises critical research questions, particularly regarding the development of the required feature spaces and the refinement of existing virtual solutions~\cite{Wisher2023,Cobb2024}. Investigating methods to improve sense-making, factual memory, and task performance is essential for maximising the efficacy of these technologies, both within virtual archaeology and across broader applications. Current research highlights several pathways to achieve this, including the use of embodiment in VR~\cite{Slater2017}, the integration of haptic feedback~\cite{Venkatesan2023}, and through means of increasing presence in general~\cite{Makowski2017}.

We aim to leverage methodologies from these domains to support hypothesis generation within virtual archaeology, specifically targeting research-oriented applications. 
In particular, we use physicalised metaphors for simulation sources in the form of 3D printed oil lamps to test the light conditions in a given monument's reconstruction.
Given the digitalised monument and lamp, we track the position of the oil lamp, as well as the users, and allow monument exploration in a co-located multi-user VR setup, where users and the lamp are positioned in the virtual space in a one-to-one relation with respect to their real-world position.
This enables users to collaboratively investigate the given monument's light conditions using only their actual bodily movements.
We present the system and the required setup and discuss its usability, scalability, and benefits. 
Furthermore, we put the presented approach into context for future projects.
With this, we provide an approach to actively incorporate digitised cultural heritage objects in research workflows in a dynamic and immersive manner. 

\section{Previous and Related Work}
As described by Marriott et al.~\cite{Marriott2018}, immersive analytics seeks to improve data understanding and decision-making through embodied and engaging analysis tools in immersive environments.
These can encompass numerous technologies and concepts, such as haptics~\cite{Emami2024}, visualisation techniques~\cite{Kraus2021}, or embodiment in VR, which increases presence~\cite{Slater2017}, in turn increasing factual memory~\cite{Makowski2017}.
Given immersive environments, information retention can be further improved if virtual humans have gestures close to or directly on an item, as discussed in a study by Craig et al.~\cite{Craig2015}.
This can be achieved by applying body tracking using tracking devices~\cite{Caserman2018,qualisys2024}, which would also imply some multi-user setup.
Such setups in immersive environments yield promises towards immersion and/or task immersion improvement according to Ch'ng et al.~\cite{Chng2023} and Houska et al.~\cite{Houska2024}, with both works stemming from the domain of virtual archaeology, where collaboration and communication were studied.

Immersive tools that use a variety of the aforementioned concepts are used in diverse domains, including cultural heritage (CH)~\cite{innocente2023framework,KerleMalcharek2025}.
Such approaches can also be situated within the broader Digital and Cyber Humanities discourse. In particular, Digital Humanities research has highlighted the role of interactive digital environments and user-centred design in creating new modes of engagement with cultural and historical material \cite{burdick2016digitalhumanities}. Furthermore, Schreibman et al. argue that digital technologies provide new means for understanding and reflecting on the processes through which knowledge is constructed \cite{schreibman2015new}.
In the context of CH, digital environments that portray digitised CH objects should be guided by established principles, such as the London Charter~\cite{beacham2006introduction} and the Seville principles~\cite{lopez2011principles}.
The former emphasises standards for 3D visualisation in humanities research, and the latter the need for theoretical rigour in computer-based heritage visualisation.

3D visualisations in humanities research are increasingly prominently done via immersive technologies.
A survey of different immersive applications in cultural heritage is provided by Bekele et al.~\cite{bekele2018survey}, who analyse the prominence and use of a variety of those technologies in immersive heritage experiences, highlighting both the potential and limitations of different approaches.
One popular choice for immersive tools is AR systems, as described by Ramtohul and Khedo~\cite{Ramtohul2024}, who provide a systematic review of AR use in virtual archaeology. 
Virtual reality also constitutes a highly used platform for a broad spectrum of application domains, including CH. 
For example, Vasic et al.~\cite{Vasic2024} use VR to analyse points of interest in artworks with 171 participants all over the world, while Kyrlitsias et al.~look into how VR can be used to give access to hardly accessible archaeological sites and what impact this has~\cite{Kyrlitsias2020}.
Also, motion tracking in the form of motion capture has a footing in the virtual archaeology domain.
This form of tracking is prominently used for intangible cultural heritage preservation, as described in the review by Skublewska-Paszkowska et al.~\cite{SkublewskaPaszkowska2022} and the STAR report by Hou et al.~\cite{Hou2022}.
Aside from intangible CH, tangible findings such as the remains of monuments play a significant role.
Combining tangible objects in the form of 3D prints with virtual environments, like VR, has potential for pre-visit, on-site and post-visit experiences~\cite{Jung2017}.
This, in turn, means that tangible user interaction with the environment can be advantageous, as shown in works like those by Saidi et al.~\cite{Saidi2019}.

Our work differentiates from the existing work by providing a low-cost, scalable concept for collaboratively exploring digitally reconstructed monuments and interacting with them physically.

\section{Aims and Use Case} 
Valorisation of models, in our context, means to utilise them beyond the scope of the well-established use case of preservation of current states and the representation of knowledge for museums or archaeological landscapes.
By the nature of the term valorisation, we aim to enhance the capacity of 3D models to communicate intrinsic information and hidden spatial relationships.
To achieve this, we leverage the principles of Immersive Analytics, creating a collaborative environment specifically designed for the exploration and interpretation of complex archaeological data. 
We strive for an immersive collaborative environment that provides a digitised version of real-world monuments intended for exploration and application of simulations  rather than passive visual representations.
A user should feel fully present, experiencing a level of immersion comparable to being physically on-site.
A domain expert should be able to reenact the use of monuments in an environment as realistic as possible to help them with conducting qualitative analyses on the object while keeping the setup scalable, that is, affordable and extensible by multiple tracked users and objects.
To address this, several critical considerations and requirements have guided our system's design.

First, the system facilitates natural walking and free movement within the shared virtual space. 
Natural walking is consistently less prone to inducing motion sickness~\cite{Saredakis2020} compared to continuous movement metaphors, and removes the necessity of controllers for navigation.
This requires enough physical space around the user to be able to walk around and explore the monument in question sufficiently.
Here, we use the Maxentius mausoleums' 3D reconstruction as a use case.
The 3D reconstruction we use has been developed by Rasch, who created an elaborate work of the current state of the mausoleum and provided technical drawings of his reconstruction hypotheses, he bases on his findings~\cite{rasch1984maxentius}. He discusses thoroughly how the now absent upper floor might have looked like and describes the lower floor, its possible use and its current state.
The 3D model as such is provided as part of the work of Kerle-Malcharek et al.~\cite{KerleMalcharek2025}, and is based on the technical drawings by Rasch. 

Second, the system integrates realistic lighting simulations driven by user interactions with physical objects that have digital copies within the virtual space.
The physical objects are 3D prints integrated into the digital space, so users can actually feel what they interact with.
In our scenario, we printed an oil lamp, which serves as a light source in the virtual space. The model of the oil lamp is a digitisation of an actual oil lamp, which is part of the national collection of Lower Austria and is also provided by the latter to the general public~\cite{CarnuntumReborn}. It is a Roman oil lamp that was found in the Carnutum area, and its model is distributed via SketchFab.

Third, since multiple users simultaneously explore the environment, it is essential to provide clear user representations that effectively communicate user position and intentions, such as viewing directions and identifying objects of interest.
Accurate co-localisation between virtual and physical objects is also essential for maintaining immersive realism.

Fourth, our approach is preferably used without wired connections to maximise usability and comfort.
No cables means more user mobility and provides an essential safety measure, as users are not at risk of tripping over cables while immersed in the VR.
Although wireless solutions like Air Link were considered, the network load from transmitting motion tracking data and user representations can lead to significant performance loss, which is why we opted for a standalone headset deployment.
By rendering scenes locally on each headset, we maintain consistent performance across all devices while significantly reducing network overhead.

\section{The System}

To achieve precise co-localisation within a shared physical space, our approach builds upon the framework introduced by Pinheiro de Sousa et al.~\cite{pinheiro2025co2}, which we modified to enhance accessibility and reproducibility.

\subsection{Original Framework}

The framework consists of two main components: the server and the user instance.

A dedicated server instance running on a Unity project continuously collects precise motion-capturing data.
This data is then distributed in real-time to individual user instances, ensuring that each participant is accurately positioned within the shared virtual environment.
Once users are correctly positioned based on the server-provided motion-capture data, the system smoothly transitions from external motion capture to the VR headset's internal inside-out tracking.
This immediate switch, triggered by receiving the first valid frame of tracking data, remains imperceptible to users.
Utilising the headset's internal tracking helps effectively maintain immersion by reducing latency and mitigating the higher latency-associated motion sickness effects.

The system periodically compares user positions against the latest motion-capturing data throughout each user session.
Should a user's position deviate beyond acceptable thresholds, an automatic calibration procedure ensures continuous positional accuracy, preserving the coherence and integrity of the shared virtual space.

\subsection{Adaptions and Extensions of the Framework}
\begin{figure}[tb]
\centerline{\includegraphics[width=\linewidth]{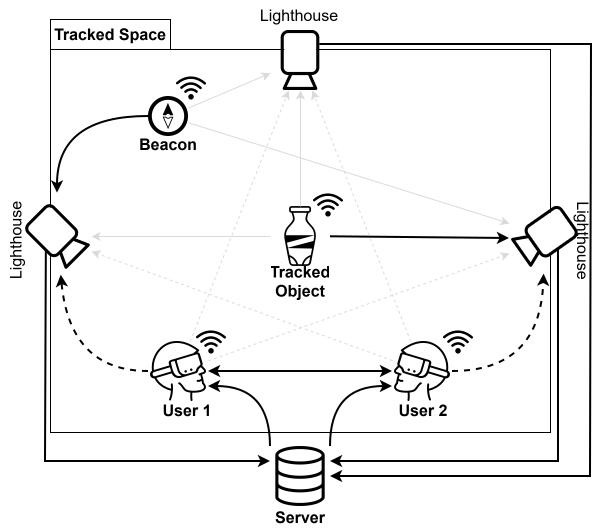}}
\caption{System communication: The server gets the positional information of the users in the beginning and for later recalibration via the lighthouses. The lighthouses are shown as cameras. After that, only the tracked objects and the reference tracker (beacon) are tracked permanently. For the users, the internal tracking is used.
The trackers are indicated through the signal symbol. The solid arrows show constant information transmission from emitter to receiver; the dotted arrows show conditional data transmission. The (solid and dotted) grey arrows have the same meaning, but are greyed out to reduce visual complexity.}
\label{fig:arch}
\end{figure}

We changed and extended several aspects of the original framework for our use case, see  Fig.~\ref{fig:arch}.
We replaced the Qualisys~\cite{qualisys2024} motion tracking system used in the original framework with an HTC Vive tracker-based solution~\cite{Merker2023}.
Instead of attaching retroreflective markers to user headsets, our approach directly tracks user positions and orientations via HTC Vive trackers.
While this change reduces overall tracking precision, given the sub-millimetre accuracy of Qualisys systems, it significantly improves accessibility through lower costs and a more user-friendly software interface.
For comparison: As per a study by Merker et al., HTC Vive trackers show a deviation across different measurements of several millimetres, $10.4\pm 4.5mm$ for the lighthouse configuration proposed by HTC, while the Vicon system remains in the sub-millimetre range for the most part~\cite{Merker2023}.

To ensure correct user positioning relative to the floor, we define a virtual origin within the physical tracking space.
To achieve this, we utilise an additional Vive tracker on the ground, ensuring it remains continuously detectable.
This ground-level tracker is a stable reference point in the shared virtual environment from which we can derive users' real-world heights.
Consequently, users have a spatial fidelity that closely resembles their physical surroundings.

\begin{figure}
\centerline{\includegraphics[width=\linewidth]{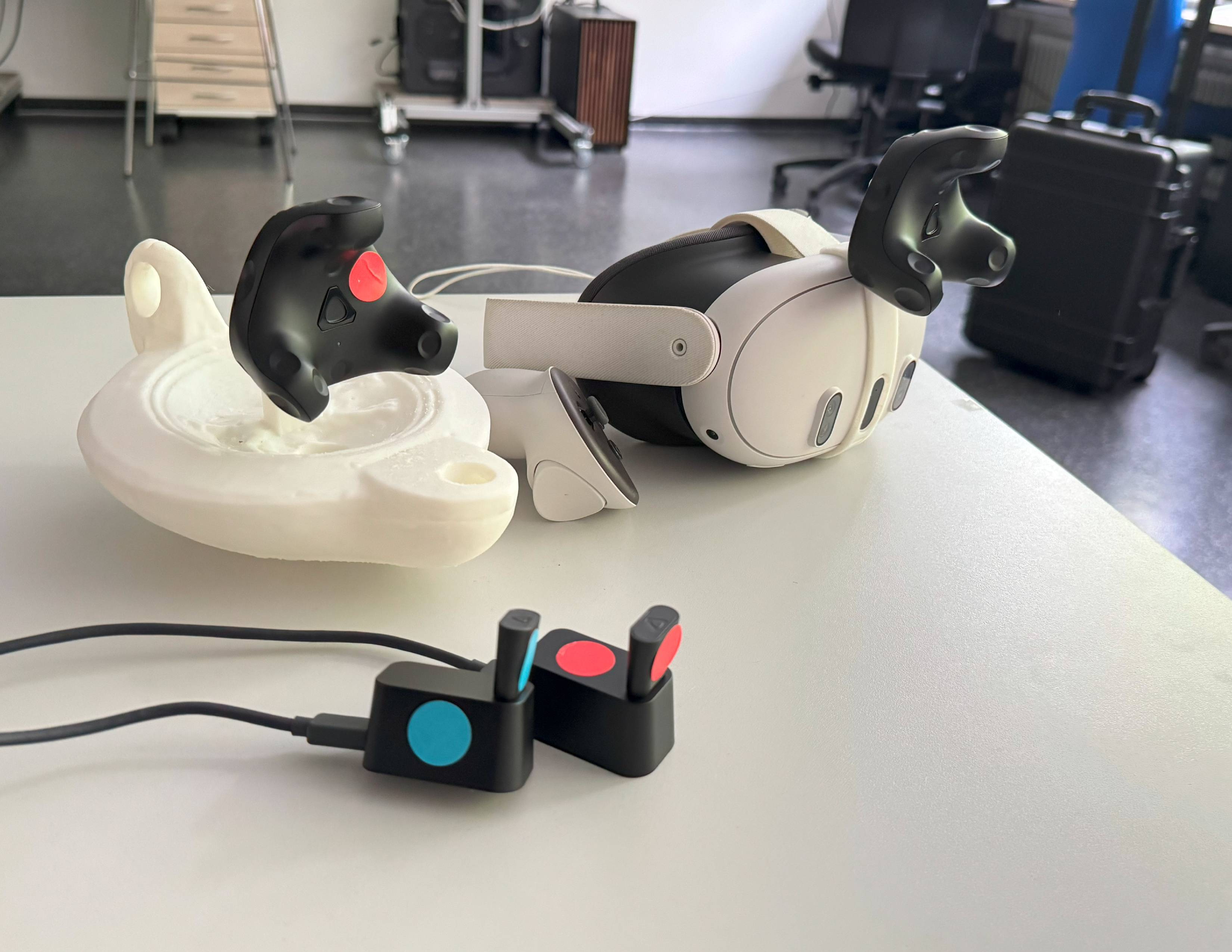}}
\caption{The setup of our system is composed of the headsets, the Vive tracking system, and 3D prints of objects (such as an oil lamp) that serve as interactable objects in the virtual scene.}
\label{fig:setup}
\end{figure}

This close resemblance is required as we extend the original framework by integrating physical objects with digital copies within the virtual environment.
The integration is achieved by 3D printing the objects intended for shared interaction, using the digital version as a prefab inside the scene and attaching Vive trackers to the physical versions.
An adapter for the tracker has been printed and attached to the object's centre, so that the orientation of the digital object is the same as for the physical referent, see Fig.~\ref{fig:setup}. Users can grab the physical copy by reaching out for the digital one.

Different lighting simulations exist; we chose a model that balances computational efficiency and visual realism, suitable for independent deployment on the Meta Quest 2 or 3 as an Android app.
We utilise the HDR rendering pipeline of Unity to deliver lighting beyond basic hard or soft shadow simulations.
The lighting simulation of the oil lamp employs Unity’s baked global illumination. The lamp's light source is represented as a Unity Point light with a 6.2-unit range, intensity of 2.11, and warm colour temperature, intended to simulate the yellowish glow of oil flames (see Fig.~\ref{fig:show}). The light uses soft shadows with an indirect multiplier of 2.11.
These parameters were chosen through visual assessment to approximate plausible oil lamp illumination.

Effective user representation is crucial for an immersive collaborative experience.
To mitigate issues arising from non-scaled character models affecting the perceived user height, 
we adopted a simplified user representation that still conveys the information necessary for effective collaboration.
To visualise the user’s head, we show a simple sphere to mark the approximate overall position and a square-shaped region to represent the headset’s position, serving as a proxy for the head’s orientation.
This minimalistic design effectively communicates user orientation while reducing network load.

For gestural interaction, we integrated a realistic hand model consisting of 26 joints per hand, making use of the hand tracking capabilities of Meta Quest headsets for smooth and realistic interaction with the environment.
We simplified the distributed hand model to ease the overall network load.
Instead of transmitting all 52 pose matrices for each user resembling the individual joints of the hand, we send one pose matrix per the then rigid hand model.
Each user instance identifies the correct data packages via unique identifiers and applies the poses to corresponding virtual hand models within the shared virtual environment.
With this simplified user model, users can perform tasks as their tracked hand instances directly reflect real-world movements.
This facilitates intuitive interactions with digital twins present both in the real and virtual worlds.
Due to the synchronised virtual hand representations across user instances, we allow for realistic collaborative interactions, which can involve pointing and gripping objects.

\section{Results}

\begin{figure}[tb]
\centerline{\includegraphics[width=\linewidth]{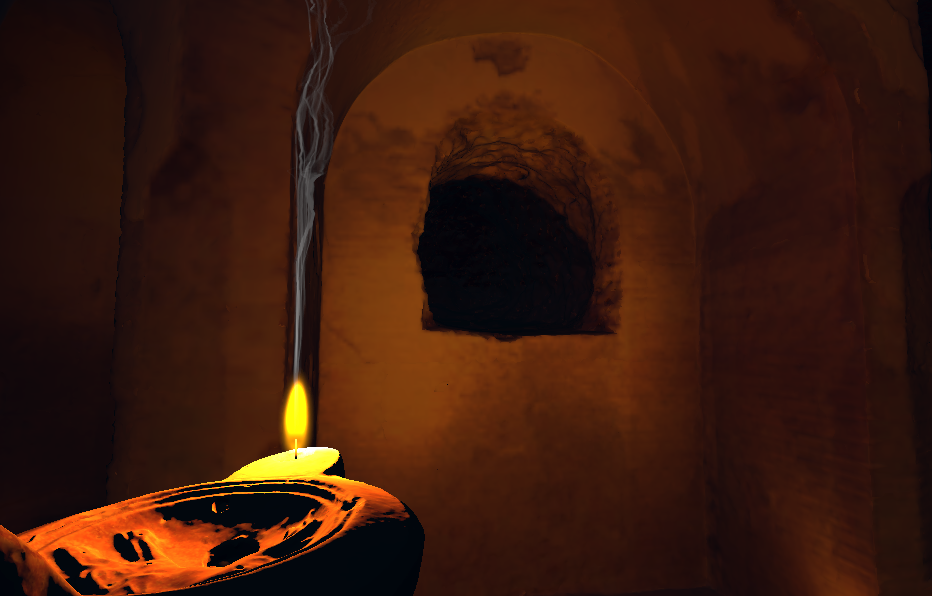}}
\caption{An image to showcase the environment from the perspective of a user. The user is using the oil lamp in a photogrammetric version of the mausoleum to test the illumination conditions inside the otherwise dark crypt.}
\label{fig:show}
\end{figure}

We have developed a virtuality system for virtual archaeology that integrates physicalisation and collaborative interaction within immersive environments. Using the reconstruction of an ancient monument as a case study, the system enables users to manipulate tangible proxies of historical light sources, allowing for real-time control and analysis of localised illumination.
This capability facilitates the investigation of ancient lighting practices, the assessment of reconstruction hypotheses concerning illumination, and the generation of new research hypotheses.
In our application example, we chose an existing 3D model of the Maxentius Mausoleum in Rome from the 4$^{th}$ century AD~\cite{KerleMalcharek2025}. Users can investigate light conditions by using metaphors that adhere to probable light sources from that time period.
In our case, we used a  Roman oil lamp that was found in the Carnutum area and its model is distributed by the national collection of Lower Austria via SketchFab. 
We adjusted the 3D model to carry the Vive Tracker with an adapter. 
Users can move light sources through the VR scene by picking them up and walking through the scene. Users are tracked fully and can actually see themselves picking up the light in digital space (Fig.~\ref{fig:show}) and its exact 3D-printed counterfeit in real space. Thus, we bring together spatial immersion, haptics, body movement, and data encoding. The latter comes in the form of a proper light source and its physicalisation, whose digitisation is integrated in virtual reality and adds actual, physically palpable objects that serve as metaphors for direct interaction with the virtual environments.

\section{Discussion and Future Work}

Our approach combines tangible‑object physicalisation, motion capture, and co‑located multi‑user VR in a digitally reconstructed monument.
We focus on a specific use case, employing those immersive analytics concepts to demonstrate how they can enrich archaeological investigations.
Our example is the ongoing question of lighting conditions inside monuments, exemplified by the Maxentius mausoleum.
By allowing users to move around freely in a virtual reconstruction and to physically manipulate historically accurate replicas (e.\,g., 3D‑printed oil lamps) while observing their digital counterparts illuminate a reconstructed monument, the system creates a closed‑loop of perception that bridges the gap between abstract 3D models and embodied experience. This concept may enhance archaeological investigations since domain experts can recreate whole situations rather than just the building itself. It makes it possible to test lighting hypotheses, assess visibility of architectural features, and explore usage scenarios that would be difficult in purely visual or desktop‑based analyses, as it allows for actual experience instead of quantitative methods such as illumination calculation, static light baking in scenes, etc.
Questions that involve human perception, which is a relevant factor in designing buildings in antiquity, become more accessible. For example: “How does the spatial impression of the room change when moving from the bright outside to the dimly lit inside?”

In addition to general perception, the collaborative nature of the environment lets multiple experts, such as archaeologists, conservators, and architects, share a common spatial reference in real time, helping in cross‑disciplinary dialogue and collective validation of interpretive claims. The immersive setting transforms static reconstructions into a dynamic research setup, where the consequences of design decisions can be observed, measured, and discussed on the spot.
Of course, not only can research-driven experiences be supported this way. In the context of museums, visitors can experience recreations more vividly, too. For instance, they could be offered guided digital tours, where the guides could use the 3D printed and tracked objects to demonstrate ritualistic practices or spatial relationships.

With respect to the system, moving around freely is only possible due to stand-alone HMDs or through data streaming, both of which have their limitations. If a Quest is used with the option of building the environment onto it, its performance is limited, and the level of realism of the recreation is thus limited, too.
In the case of outsourcing the rendering to a PC and just streaming onto the devices, the bandwidth can become an issue. 
Thus, the level of realism faces the same problems as it does in the gaming industry, for instance. 
Therefore, future work should seek to apply solutions such as ours to digitised objects, which have much higher computational demands due to their level of detail, using performance optimisation techniques from the gaming industry.
Depending on the requirements, such as using high-detail models acquired from various CH digitisation pipelines, wireless connection may not be an option, which currently limits the applicability of our system.
Another aspect with respect to realism is a more realistic light modelling than the currently employed one is required. Our lighting simulation was created by assessing visual plausibility, instead of physical accuracy. While this is enough for the scope of our work, which is the system itself, proper analyses for cultural heritage objects require an illumination model that was designed to fit the needs that are defined by the domain experts who actually want to investigate the monument. This could be complemented by calibrating the actual illumination of such lamps digitally, through measuring their properties using real-life replicas.
Another limitation is the tracking.
While Vive Trackers scale well in terms of cost and maintenance, SteamVR does not allow the use of more than 16 trackers by default, limiting the number of users and objects in one scene.
Furthermore, the assignment of devices depends on device registration based on when each device has been turned on and requires a calibration step at the beginning.
Also, a limitation compared to the marker-based Qualisys system is that physical objects must be large enough to accommodate a Vive tracker, potentially posing challenges when integrating smaller objects accurately.
With regards to Qualisys, the Vive tracker also lacks precision, albeit it is partially compensated for by modern headsets' internal tracking, which we utilise in our system. However, the tracked objects are potentially subject to drift.

Thus, future work could add auto-calibration for the system and attached devices, making it a plug-and-play tool that can be integrated into any applicable Unity environment. Further possible extensions include improving the multi-user experience through (semi-)realistic avatars, transmitting full hand joints, and replacing the current HDR pipeline with a real‑time global illumination engine. While we consulted domain experts in archaeology and ancient Roman history (co-authors) throughout development and demonstrated the system, a comprehensive evaluation remains a key limitation of this work. Controlled experiments with expert users, for example, to quantify gains in hypothesis validation speed, recall of spatial relationships, and perceived presence compared with traditional desktop‑based tools, could be additional future work.

\section{Conclusion}
We present a system which allows for collaborative and qualitative analysis of cultural heritage objects.
The system combines motion‑capture tracking, HTC Vive Trackers, and 3D‑printed replicas of historical artefacts, enabling users to explore reconstructed monuments in a physically grounded, collaborative environment while analysing simulations, for example, the monument’s illumination.
Our example utilises the 3D printed versions of antique Roman oil lamps with digital versions of those inside the reconstruction of the Maxentius Mausoleum in Rome.
But the general concept we present is applicable to any setting of digitised monuments.

With this system, we argue that replacing an expensive system (Qualisys) with affordable Vive Trackers can reduce hardware costs while still providing sufficient accuracy for hypothesis‑driven investigations. Physicalising simulation sources allows researchers to manipulate illumination directly, supporting the evaluation of lighting‑related reconstruction or usage hypotheses. In addition, our lightweight network protocol and streamlined avatar representation keep bandwidth modest, allowing several participants to share a common virtual space with real‑time responsiveness. Natural walking and hand tracking also reduce the risk of motion sickness and strengthen the sense of “being there”. Thus, domain experts can actively interact with a mainly digital environment, as people from the time period in question might have
through physical interaction, giving insights into their probable motivations behind architectural decisions.

\section*{Acknowledgment}

We acknowledge funding by DFG, project ID 251654672 -- TRR 161

\bibliographystyle{IEEEtran}
\bibliography{bib}

\begin{thebibliography}{10}
\providecommand{\url}[1]{#1}
\csname url@samestyle\endcsname
\providecommand{\newblock}{\relax}
\providecommand{\bibinfo}[2]{#2}
\providecommand{\BIBentrySTDinterwordspacing}{\spaceskip=0pt\relax}
\providecommand{\BIBentryALTinterwordstretchfactor}{4}
\providecommand{\BIBentryALTinterwordspacing}{\spaceskip=\fontdimen2\font plus
\BIBentryALTinterwordstretchfactor\fontdimen3\font minus \fontdimen4\font\relax}
\providecommand{\BIBforeignlanguage}[2]{{%
\expandafter\ifx\csname l@#1\endcsname\relax
\typeout{** WARNING: IEEEtran.bst: No hyphenation pattern has been}%
\typeout{** loaded for the language `#1'. Using the pattern for}%
\typeout{** the default language instead.}%
\else
\language=\csname l@#1\endcsname
\fi
#2}}
\providecommand{\BIBdecl}{\relax}
\BIBdecl

\bibitem{Ramtohul2024}
A.~Ramtohul and K.~K. Khedo, ``Augmented reality systems in the cultural heritage domains: A systematic review,'' \emph{Digital Applications in Archaeology and Cultural Heritage}, vol.~32, p. e00317, 2024.

\bibitem{RodriguezGarcia2024}
B.~Rodriguez-Garcia, H.~Guillen-Sanz, D.~Checa, and A.~Bustillo, ``A systematic review of virtual {3D} reconstructions of cultural heritage in immersive virtual reality,'' \emph{Multimedia Tools and Applications}, vol.~83, no.~42, pp. 89\,743--89\,793, 2024.

\bibitem{reilly1991towards}
P.~Reilly, ``Towards a virtual archaeology,'' in \emph{Proc.~CAA 1990}.\hskip 1em plus 0.5em minus 0.4em\relax Oxford: Tempus Reparatum, 1990, pp. 133--139.

\bibitem{doerr2009ontologies}
M.~Doerr, ``Ontologies for cultural heritage,'' in \emph{Handbook on ontologies}.\hskip 1em plus 0.5em minus 0.4em\relax Springer, 2009, pp. 463--486.

\bibitem{Wisher2023}
I.~Wisher, P.~Pettitt, and R.~Kentridge, ``The deep past in the virtual present: developing an interdisciplinary approach towards understanding the psychological foundations of palaeolithic cave art,'' \emph{Scientific Reports}, vol.~13, no.~1, 2023.

\bibitem{Cobb2024}
P.~J. Cobb and H.~Azizbekyan, ``Experiments with mixed and augmented reality ({MR/AR}) for archaeological data collection and use during fieldwork: Vision for the future,'' \emph{Journal of Computer Applications in Archaeology}, vol.~7, no.~1, pp. 370--387, 2024.

\bibitem{Slater2017}
M.~Slater, \emph{Implicit learning through embodiment in immersive virtual reality}.\hskip 1em plus 0.5em minus 0.4em\relax Springer Singapore, 2017, pp. 19--33.

\bibitem{Venkatesan2023}
R.~K. Venkatesan, D.~Banakou, M.~Slater, and M.~M., ``Haptic feedback in a virtual crowd scenario improves the emotional response,'' \emph{Frontiers in Virtual Reality}, vol.~4, 2023.

\bibitem{Makowski2017}
D.~Makowski, M.~Sperduti, S.~Nicolas, and P.~Piolino, ``“being there” and remembering it: Presence improves memory encoding,'' \emph{Consciousness and Cognition}, vol.~53, pp. 194--202, 2017.

\bibitem{Marriott2018}
K.~Marriott, F.~Schreiber, T.~Dwyer, K.~Klein, N.~H. Riche, T.~Itoh, W.~Stuerzlinger, and B.~H. Thomas, \emph{Immersive Analytics}, ser. LNCS.\hskip 1em plus 0.5em minus 0.4em\relax Springer, 2018, vol. 11190.

\bibitem{Emami2024}
M.~Emami, A.~Bayat, R.~Tafazolli, and A.~Quddus, ``A survey on haptics: Communication, sensing and feedback,'' \emph{IEEE Communications Surveys \& Tutorials}, p.~1, 2024.

\bibitem{Kraus2021}
M.~Kraus, J.~Fuchs, B.~Sommer, K.~Klein, U.~Engelke, D.~Keim, and F.~Schreiber, ``Immersive analytics with abstract {3D} visualizations: A survey,'' \emph{Computer Graphics Forum}, vol.~41, no.~1, pp. 201--229, 2021.

\bibitem{Craig2015}
S.~D. Craig, J.~Twyford, N.~Irigoyen, and S.~A. Zipp, ``A test of spatial contiguity for virtual human’s gestures in multimedia learning environments,'' \emph{Journal of Educational Computing Research}, vol.~53, no.~1, pp. 3--14, 2015.

\bibitem{Caserman2018}
P.~Caserman, A.~Garcia-Agundez, R.~Konrad, S.~Göbel, and R.~Steinmetz, ``Real-time body tracking in virtual reality using a vive tracker,'' \emph{Virtual Reality}, vol.~23, no.~2, pp. 155--168, 2018.

\bibitem{qualisys2024}
\BIBentryALTinterwordspacing
{Qualisys AB}, \emph{Qualisys motion capture system}, Qualisys AB, Packhusgatan 6, 411 13 Gothenburg, Sweden, 2024. [Online]. Available: \url{https://www.qualisys.com}
\BIBentrySTDinterwordspacing

\bibitem{Chng2023}
E.~Ch’ng, S.~Cai, P.~Feng, and D.~Cheng, ``Social augmented reality: Communicating via cultural heritage,'' \emph{Journal on Computing and Cultural Heritage}, vol.~16, no.~2, pp. 1--26, 2023.

\bibitem{Houska2024}
P.~Houska, A.~Masur, S.~P. Kloiber, S.~Lengauer, S.~Karl, and R.~Preiner, ``Computer-assisted collaborative fragment matching of incomplete stone artifacts,'' in \emph{GCH 2024 - Eurographics Workshop on Graphics and Cultural Heritage}.\hskip 1em plus 0.5em minus 0.4em\relax The Eurographics Association, 2024.

\bibitem{innocente2023framework}
C.~Innocente, L.~Ulrich, S.~Moos, and E.~Vezzetti, ``A framework study on the use of immersive xr technologies in the cultural heritage domain,'' \emph{Journal of Cultural Heritage}, vol.~62, pp. 268--283, 2023.

\bibitem{KerleMalcharek2025}
W.~Kerle-Malcharek, N.~Hann-von Weyhern, U.~Hailer, S.~Diefenbach, S.~P. Feyer, K.~Klein, and F.~Schreiber, ``The junction of immersive analytics and virtual reconstructions – a case study on the mausoleum of emperor maxentius,'' in \emph{2025 IEEE International Conference on Cyber Humanities (IEEE-CH)}.\hskip 1em plus 0.5em minus 0.4em\relax IEEE, 2025, pp. 1--6.

\bibitem{burdick2016digitalhumanities}
A.~Burdick, J.~Drucker, P.~Lunenfeld, T.~Presner, and J.~Schnapp, \emph{Digital\_Humanities}.\hskip 1em plus 0.5em minus 0.4em\relax mit Press, 2016.

\bibitem{schreibman2015new}
S.~Schreibman, R.~Siemens, and J.~Unsworth, \emph{A new companion to digital humanities}.\hskip 1em plus 0.5em minus 0.4em\relax John Wiley \& Sons, 2015.

\bibitem{beacham2006introduction}
R.~Beacham, H.~Denard, F.~Niccolucci \emph{et~al.}, ``An introduction to the london charter,'' \emph{Joint Event CIPA/VAST/EG/EuroMed}, vol.~1, pp. 1--6, 2006.

\bibitem{lopez2011principles}
V.~M. Lopez-Menchero and A.~Grande, ``The principles of the seville charter,'' in \emph{CIPA symposium proceedings}, vol. 2011, 2011, pp. 2--6.

\bibitem{bekele2018survey}
M.~K. Bekele, R.~Pierdicca, E.~Frontoni, E.~S. Malinverni, and J.~Gain, ``A survey of augmented, virtual, and mixed reality for cultural heritage,'' \emph{Journal on Computing and Cultural Heritage (JOCCH)}, vol.~11, no.~2, pp. 1--36, 2018.

\bibitem{Vasic2024}
I.~Vasic, R.~Quattrini, R.~Pierdicca, A.~Mancini, and B.~Vasic, ``3vr: Vice versa virtual reality algorithm to track and map user experience,'' \emph{Journal on Computing and Cultural Heritage}, vol.~17, no.~3, pp. 1--19, 2024.

\bibitem{Kyrlitsias2020}
C.~Kyrlitsias, M.~Christofi, D.~Michael-Grigoriou, D.~Banakou, and A.~Ioannou, ``A virtual tour of a hardly accessible archaeological site: The effect of immersive virtual reality on user experience, learning and attitude change,'' \emph{Frontiers in Computer Science}, vol.~2, 2020.

\bibitem{SkublewskaPaszkowska2022}
M.~Skublewska-Paszkowska, M.~Milosz, P.~Powroznik, and E.~Lukasik, ``3d technologies for intangible cultural heritage preservation—literature review for selected databases,'' \emph{Heritage Science}, vol.~10, no.~1, p.~24, 2022.

\bibitem{Hou2022}
Y.~Hou, S.~Kenderdine, D.~Picca, M.~Egloff, and A.~Adamou, ``Digitizing intangible cultural heritage embodied: State of the art,'' \emph{Journal on Computing and Cultural Heritage}, vol.~15, no.~3, pp. 1--20, 2022.

\bibitem{Jung2017}
T.~H. Jung and M.~C. tom Dieck, ``Augmented reality, virtual reality and {3D} printing for the co-creation of value for the visitor experience at cultural heritage places,'' \emph{Journal of Place Management and Development}, vol.~10, no.~2, pp. 140--151, 2017.

\bibitem{Saidi2019}
H.~Saidi, M.~Serrano, P.~Irani, C.~Hurter, and E.~Dubois, \emph{On-body tangible interaction: Using the body to support tangible manipulations for immersive environments}.\hskip 1em plus 0.5em minus 0.4em\relax Springer, 2019, pp. 471--492.

\bibitem{Saredakis2020}
D.~Saredakis, A.~Szpak, B.~Birckhead, H.~A.~D. Keage, A.~Rizzo, and T.~Loetscher, ``Factors associated with virtual reality sickness in head-mounted displays: A systematic review and meta-analysis,'' \emph{Frontiers in Human Neuroscience}, vol.~14, 2020.

\bibitem{rasch1984maxentius}
J.~J. Rasch, \emph{Spätantike Zentralbauten in Rom und Latium}.\hskip 1em plus 0.5em minus 0.4em\relax von Zabern, 1984, das Maxentius-Mausoleum an der Via Appia in Rom.

\bibitem{CarnuntumReborn}
{Niederösterreich 3D}, ``{Carnuntum Reborn 3D},'' \url{https://www.noe-3d.at/car\_reborn\_lampe919.php}, 2021, accessed: 2026-05-05.

\bibitem{pinheiro2025co2}
C.~A.~P. de~Sousa, N.~Gröne, M.~Günther, and O.~Deussen, ``Co-located {VR} with hybrid slam-based {HMD} tracking and motion capture synchronization,'' GI Workshop 2025 on Virtual and Augmented Reality, 2025.

\bibitem{Merker2023}
S.~Merker, S.~Pastel, D.~Bürger, A.~Schwadtke, and K.~Witte, ``Measurement accuracy of the htc vive tracker 3.0 compared to vicon system for generating valid positional feedback in virtual reality,'' \emph{Sensors}, vol.~23, no.~17, p. 7371, 2023.

\end{thebibliography}

\end{document}